\documentclass[conference]{IEEEtran}
\IEEEoverridecommandlockouts    
\usepackage{booktabs}
\usepackage{multirow}
\usepackage{graphicx}
\usepackage{amsmath,amssymb}
\usepackage{tikz}
\usetikzlibrary{positioning,arrows.meta,shapes.geometric,fit,backgrounds}
\usepackage[hidelinks]{hyperref}
\usepackage{verbatim}
\usepackage{cite}

\newcommand{\Nreuse}{N_{\mathrm{reuse}}}
\newcommand{\Wkey}{W_{\mathrm{key}}}

\begin{document}

\title{Benchmarking Stateful Post-Quantum Signatures \\ Under Failover in Redundant Industrial Controllers}

\author{
\thanks{This work was performed under the following financial assistance award
70NANB25H136 from U.S. Department of Commerce, National Institute of Standards
and Technology}
\IEEEauthorblockN{
Rishabh Das,
Gerald Agendia,
Douglas Bowie,
Jibriel Adjei
}
\IEEEauthorblockA{
J. Warren McClure School of Emerging Communication Technologies, Scripps College of Communication\\
Ohio University, Athens, OH, USA\\
\{rishabh.das,ga097624,bowie,ja501625\}@ohio.edu
}\vspace{-.9cm}
}

\maketitle

\begin{abstract}
Stateful hash-based signature (HBS) schemes such as LMS and XMSS require each
one-time-signature (OTS) leaf to sign at most one message. Redundant industrial
controllers complicate this requirement because failover and recovery can
transfer signing authority to a controller with stale or overlapping state.
This work examines stateful post-quantum signing as a redundancy,
availability, and recovery problem in industrial controllers. We build a
two-controller Raspberry~Pi~5 testbed running OpenPLC and evaluate runtime
failures, state-management strategies, lifecycle recovery, and control-loop
timing. The experiments produce four main findings. First, runtime failures cause OTS
reuse when redundant controllers operate from overlapping signing state.
Second, preventing overlap requires either coordination, reserved OTS capacity, or stateless signing. Each approach preserves safety through a different tradeoff. Third, lifecycle
recovery can reintroduce previously consumed signing state unless the returning
controller is restricted to capacity established as unspent. Finally, the
evaluated signing failures and safeguards do not disrupt the PLC control task. These results show that stateful HBS can support redundant industrial
controllers, but safe failover requires explicit management of signing
authority across both runtime operation and recovery. We also show that preallocated disjoint
capacity can preserve both OTS safety and partition-time signing availability,
but only for a bounded signing horizon.
\end{abstract}


\section{Introduction}
\label{sec:intro}

Industrial control systems (ICS) monitor and control physical processes in sectors such as manufacturing, energy, water, and transportation. Their controllers often remain in service for decades because replacing industrial equipment can require plant shutdowns, revalidation, and integration with legacy sensors, actuators, and control networks. The long service life means that controllers may need to authenticate firmware, attestation evidence, and audit records well into the period when quantum attacks become practical. Post-quantum migration is therefore a long-term requirement for industrial controller deployments.

NIST recommends the stateful hash-based signature schemes LMS and XMSS for applications that require hash-based post-quantum signatures \cite{sp800208}. These schemes rely on a strict state-management requirement, and each one-time-signature (OTS) key must sign at most one message. Reusing an OTS key violates that requirement and can enable message forgery \cite{fluhrer2023}. Because OTS reuse can enable forgery, we treat signing two different messages with the same OTS leaf as a safety violation. Redundant controllers make this requirement difficult to enforce. In a hot-standby configuration, a second controller must be ready to assume signing authority after a failure. If both controllers must preserve the same public-key identity, they must also coordinate the state associated with that signing key. A stale standby can resume from an OTS index that the active controller has already consumed. A network partition can also allow both controllers to sign from the same state at the same time. IETF guidance identifies state synchronization, reservation, and sectorization as possible controls \cite{ietfhbs}. However, existing work does not quantify how failover and recovery affect OTS reuse in redundant industrial controllers.

We study this gap on a redundant industrial-controller testbed. The
contributions of this work are:

\begin{itemize}

\item We characterize the runtime conditions that cause OTS reuse in redundant
controllers and show how stale takeover and split brain expose overlapping
signing state.

\item We quantify the safety--availability tradeoffs of preventing OTS reuse
through synchronous coordination, disjoint reservation, and stateless signing.

\item We characterize how failback, image rollback, and controller replacement
can reintroduce consumed signing state and identify the recovery conditions
required to preserve OTS safety.

\item We show experimentally that signing-plane failures and safety mechanisms
can be isolated from the PLC control task on the evaluated platform, with no
deadline misses across 120{,}000 control cycles.

\end{itemize}
The remainder of this paper is organized as follows. Section~II reviews prior
work on stateful HBS and signing-state management. Section~III presents the
system model, testbed, failure scenarios, and mitigation strategies. Section~IV
evaluates runtime state divergence, mitigation costs, lifecycle recovery, and
control-loop timing. Section~V concludes the paper and outlines directions for
future work.

\section{Related Work}
\label{sec:related}

Prior work on stateful hash-based signatures establishes the state requirement
that motivates our safety metric. Buchmann et al.~\cite{buchmann2011xmss}
introduced XMSS, while NIST later standardized the use of XMSS and LMS
\cite{sp800208}. Groot Bruinderink and H\"ulsing
\cite{bruinderink2018} and Fluhrer \cite{fluhrer2023} analyze the security
consequences of reusing one-time signing keys. These studies show why a signer
must prevent an OTS leaf from signing more than one message. Our work uses this
requirement as the safety property and measures when redundant-controller
failures cause OTS reuse.

A second body of work addresses state management when stateful HBS spans
multiple components. McGrew et al.~\cite{mcgrew2016} study synchronization
failures and state reservation for hash-based signatures. ETSI
\cite{etsi103692} and the IETF \cite{ietfhbs} describe mechanisms for state
storage, backup, reservation, and recovery. Kelsey et al.~\cite{kelsey2025}
develop distributed HBS schemes in which multiple parties participate in
signing. Wagner et al.~\cite{wagner2024} consider redundant signing hardware
and divide HBS signing capacity across hardware modules. These approaches
show that coordination or partitioned key capacity can prevent multiple
signers from consuming the same state. Our work tests these principles in a
hot-standby controller model and measures their safety, availability, latency,
and key-capacity costs during failover and partition.

Post-quantum cryptography has also been studied in industrial and embedded
systems. Meng et al.~\cite{meng2025} examine protection of post-quantum
signing keys in Industrial Internet deployments, and Liu
\cite{liu2026} studies hash-based post-quantum signatures for Industrial IoT
devices. This work demonstrates the relevance of post-quantum signatures to
industrial systems, but it does not study how redundant control architectures
interact with stateful signing. We address this gap by measuring OTS reuse and mitigation cost on industrial controllers during failover and recovery.

\section{Failure Model and Testbed}
\label{sec:model}
\subsection{System Model and Signing-State Measurement}
\label{sec:sysmodel}

We model a hot-standby controller pair that preserves one signing identity
across failover. Controllers A and B present this identity to verifiers. We
provision both controllers with the same LMS key material and initial signing
state, so signatures from either controller verify under the same public key.
One controller holds the ACTIVE role and signs evidence. The other remains in
STANDBY, receives signing-state updates, and assumes signing authority after
failover. OpenPLC \cite{openplc,causal,multi} runs independently on both controllers, and the signing
process executes on non-control cores.

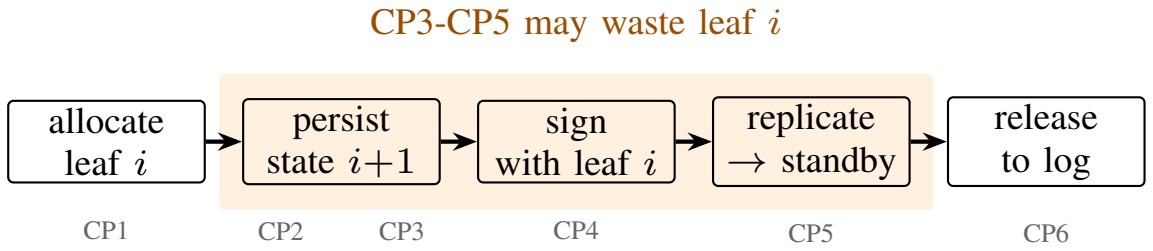
\begin{figure}[t]
\centering
\begin{tikzpicture}[
  node distance=2.4mm,
  stage/.style={
    draw,
    rounded corners=1pt,
    minimum height=5.4mm,
    minimum width=13mm,
    font=\scriptsize,
    inner sep=1.2pt,
    align=center
  },
  cp/.style={font=\tiny, color=black!60},
  arr/.style={-{Stealth[length=1.6mm]}, thick}
]

\node[stage] (a) {allocate\\leaf $i$};
\node[stage, right=of a] (p) {persist\\state $i{+}1$};
\node[stage, right=of p] (s) {sign\\with leaf $i$};
\node[stage, right=of s] (r) {replicate\\$\to$ standby};
\node[stage, right=of r] (rel) {release\\to log};

\draw[arr] (a) -- (p);
\draw[arr] (p) -- (s);
\draw[arr] (s) -- (r);
\draw[arr] (r) -- (rel);

\node[cp, below=1.2mm of a] {CP1};
\node[cp, below=1.2mm of p, xshift=-4mm] {CP2};
\node[cp, below=1.2mm of p, xshift=4mm] {CP3};
\node[cp, below=1.2mm of s] {CP4};
\node[cp, below=1.2mm of r] {CP5};
\node[cp, below=1.2mm of rel] {CP6};

\begin{scope}[on background layer]
\node[
  fit=(p)(s)(r),
  fill=orange!12,
  rounded corners=1pt,
  inner sep=1.5mm
] {};
\end{scope}

\node[
  font=\scriptsize,
  color=orange!60!black,
  above=2.6mm of s
] {CP3-CP5 may waste leaf $i$};

\end{tikzpicture}

\caption{Signing-state lifecycle and the six crash checkpoints
(CP1-CP6). Crashes at CP3-CP5 occur after durable state advancement
but before signature release and may strand leaf $i$.}
\label{fig:pipeline}

\end{figure}

The model represents replicated signing authority under a fixed public-key
identity. Because both controllers share the same signing identity, they must
maintain consistent signing state across failover. We instrument the signing pipeline to determine when a controller consumes and
releases OTS capacity \cite{PUF}. Fig.~\ref{fig:pipeline} shows six checkpoints in
execution order: \textsc{allocate}, \textsc{persist-begin},
\textsc{persist-commit}, \textsc{sign-complete}, \textsc{repl-ack}, and
\textsc{release}. We use signature release as the safety boundary because only
a released signature can create an OTS collision visible to a verifier.

Each signer records every released signature in an append-only log. The record
contains the controller identifier, public-key hash, OTS index, message hash,
and signature hash. LMS embeds the OTS index in the signature, so we recover
the leaf index from the released signature rather than from the signer's
internal state.

We merge the logs from both controllers and classify OTS reuse as

\begin{equation}
\begin{split}
\text{reuse} \iff {} & \text{same public key} \wedge \text{same OTS leaf} \\
 & {} \wedge \text{distinct message hashes}.
\end{split}
\end{equation}

All reported safety results use the OTS-reuse rule above. Stateless signatures contain no OTS
index and therefore produce no OTS collision groups. Before each stateful
experiment, the harness also verifies that both controllers use the same
public-key identity.

For recovery experiments, we use the highest released OTS index in the merged logs as a high-water mark. This models a trusted append-only observer
that survives controller recovery. The high-water mark prevents recovery below
known consumed capacity, but it does not coordinate live signing during a
network partition.We next describe the testbed used to implement this model.

\subsection{Testbed}
We implement the system model on two Raspberry~Pi~5 controllers running OpenPLC \cite{openplc}. Table~\ref{tab:platform} summarizes the platform. Both controllers remain active throughout the experiments, and the signing process runs separately from the control workload. We build liboqs from a pinned commit \cite{liboqs} with stateful signing enabled and link the signing daemon directly to the library. An external orchestrator controls the signing processes, injects faults over SSH, and records each run. We also monitor temperature and throttling state and exclude runs affected by thermal throttling.

\begin{table}[t]
\caption{Experimental Platform}
\label{tab:platform}
\centering
\scriptsize
\setlength{\tabcolsep}{3.5pt}
\begin{tabular}{@{}ll@{}}
\toprule
Controllers A, B & Raspberry Pi 5, Cortex-A76 4-core, 2\,GB, SD storage \\
OS / kernel & Debian (RPi), Linux 6.18.34 \\
Toolchain & gcc 14.2.0, OpenSSL 3.x \\
Crypto library & liboqs 0.16.0 (commit \texttt{74c2b44}), stateful \\
 & signing enabled at build time \\
Control plane & OpenPLC runtime, active on both nodes \\
Stateful scheme & LMS\_SHA256\_H10\_W4 ($2^{10}$ leaves, 2{,}512\,B sig.) \\
Stateless schemes & ML-DSA-65 (3{,}309\,B), SLH-DSA-SHA2-128s (7{,}856\,B) \\
Signer affinity & cores 2--3 (control loop on cores 0--1) \\
\bottomrule
\end{tabular}
\vspace{-.5 cm}
\end{table}

\subsection{Failure Scenarios and Mitigation Strategies}
\label{sec:failures}

This work focuses on failures that can cause two controllers to operate from different signing states. During the analysis, the controllers and signing software remain trusted. This lets us attribute any observed failure to signing-state management.

We evaluate two ways in which signing state can diverge. The first arises from three types of runtime failures. A \emph{process crash} terminates the signer during the signing pipeline. A \emph{stale takeover} promotes the standby after the active controller has advanced beyond its replicated state. A \emph{split brain} allows both controllers to sign after communication between them is lost. During network partitions, we block only controller-to-controller traffic. The control and management paths remain available.

The second source of divergence arises from three types of lifecycle recovery. We evaluate \emph{failback},
where a repaired controller returns with pre-failure state; \emph{image
rollback}, where an operator restores an older system image; and
\emph{replacement}, where new hardware receives previously stored signing
state. Each event can restore OTS capacity that has already been consumed.

The failure and recovery events can leave a controller with stale state or allow two controllers to consume the same OTS capacity. We therefore compare six
signing-state strategies:
\begin{itemize}
\item \textbf{S0 naive}: state is written without \texttt{fsync}, and
replication does not wait for acknowledgment.

\item \textbf{S1 durable-local}: state is persisted before signature release,
but the controllers do not coordinate signing state.

\item \textbf{S2 synchronous}: signature release requires durable local state
and acknowledgment from the standby. Signing stops when the standby is
unreachable.

\item \textbf{S3 disjoint reservation}: each controller receives a
non-overlapping range of OTS leaves and advances state only within that range
\cite{ietfhbs}.

\item \textbf{S4 TPM-anchored epoch}: a TPM monotonic counter detects recovery
from an older local signing epoch.

\item \textbf{S5 stateless:} ML-DSA-65~\cite{fips204} and
SLH-DSA-SHA2-128s~\cite{fips205} require no OTS signing state.
\end{itemize}

The comparison measures how each strategy affects OTS safety, signing availability, latency, and key capacity.

\section{Results}
\label{sec:results}
The analysis first establishes a clean baseline of normal signing behavior before injecting faults. We release 1{,}000 LMS signatures and measure signing time, persistence time, and OTS reuse.

The median signing time is 471ms (p95 556ms, p99 652ms). Durable-state persistence requires 8.5ms at the median (p95 42ms, p99 70ms). The baseline confirms that sequential signing preserves OTS uniqueness. We next evaluate whether failures can cause a controller to reuse previously consumed signing state.

\subsection{Signing-State Divergence Under Runtime Failures}

\begin{figure}[t]
\centering
\includegraphics[width=\columnwidth]{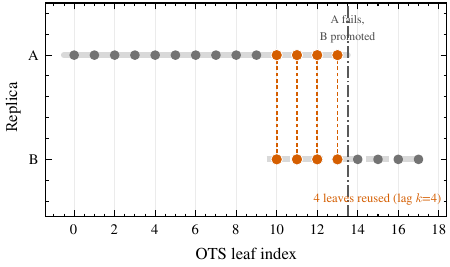}
\caption{OTS collision after stale takeover at $k=4$ under S0.
B re-signs leaves 10--13 after promotion.}
\label{fig:collision}
\end{figure}

\begin{figure}[t]
\centering
\includegraphics[width=\columnwidth]{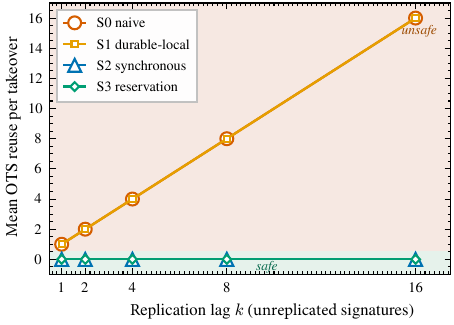}
\vspace{-.3cm}
\caption{OTS reuse versus replication lag at stale takeover
(30 trials per point).}
\label{fig:lag}
\vspace{-.5cm}
\end{figure}

\begin{table}[t]
\caption{Split-Brain Outcomes by Strategy and Partition Length}
\label{tab:split}
\centering
\scriptsize
\setlength{\tabcolsep}{3.5pt}
\begin{tabular}{@{}lcccc@{}}
\toprule
Strategy & Partition (s) & Mean $\Nreuse$ & Signing avail. & Safe horizon \\
\midrule
S0 naive         & 2 / 4 / 8 & 2.0 / 3.6 / 5.5 & 100\,\% & --- \\
S1 durable-local & 2 / 4 / 8 & 2.0 / 3.5 / 5.4 & 100\,\% & --- \\
S2 synchronous   & 2 / 4 / 8 & 0 / 0 / 0       & 0\,\%   & unbounded \\
S3 disjoint      & 2 / 4 / 8 & 0 / 0 / 0       & 100\,\% & $B/\lambda$ \\
\bottomrule
\end{tabular}
\end{table}
\vspace{-.2cm}
\begin{figure}[t]
\centering
\includegraphics[width=\columnwidth]{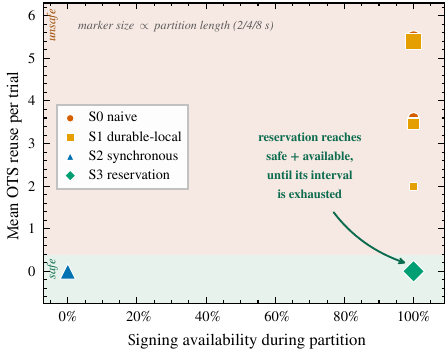}
\caption{Signing safety and availability under split brain.
Each point represents one strategy and partition-length condition.}
\label{fig:envelope}
\vspace{-.5cm}
\end{figure}
The fault-free baseline shows that sequential signing does not reuse OTS
leaves. We next determine whether runtime failures create reuse and whether
reuse depends on divergence between controller states. We evaluate process
crashes, stale takeover, and split brain. We also repeat the takeover and
split-brain tests with XMSS to determine whether the failure mechanism is
specific to LMS.

For process crashes, we terminate the signer at each of the six checkpoints in
Fig.~\ref{fig:pipeline} under S0 and S1. We run 30 trials per checkpoint,
restart the signer from durable state, and compare the release logs before and
after the crash. For stale takeover, we stop replication and allow A to release
$k\in\{1,2,4,8,16\}$ additional signatures before promoting B. We run 30
trials per lag and strategy. For split brain, we block controller-to-controller
traffic for 2, 4, or 8\,s and allow both controllers to sign. We evaluate S0,
S1, S2, and S3 with 30 trials per condition. Finally, we repeat stale takeover
at $k=4$ and a 4\,s split brain with XMSS-SHA2\_10\_256 using 15 trials per
condition.

Process crashes produce no OTS reuse in any of the 360 runs. Crashes after
state persistence but before signature release waste one leaf, but they do not
reuse a released leaf. Stale takeover produces a different result.
Fig.~\ref{fig:collision} shows one collision example at $k=4$, and
Fig.~\ref{fig:lag} shows how reuse changes with replication lag. Under S0 and
S1, B reuses exactly $k$ leaves at every tested lag in all 150 trials per
strategy. S2 and S3 produce zero reuse.

Table~\ref{tab:split} reports the split-brain outcomes across partition
durations, and Fig.~\ref{fig:envelope} shows the resulting
safety--availability tradeoff. Under S0 and S1, mean reuse increases from
2.0 leaves at 2\,s to 5.5 leaves for S0 and 5.4 leaves for S1 at 8\,s.
S2 produces zero reuse but releases no signatures during the partition. S3
produces zero reuse and maintains 100\,\% signing availability across all 90
partition runs.

XMSS follows the same failure pattern. Stale takeover reuses 4.0 leaves in all
15 trials, and the 4\,s split-brain experiment reuses 64.0 leaves in all 15
trials.

The results show that process interruption alone does not cause OTS reuse in
the evaluated pipeline. Reuse occurs when controllers sign from overlapping
state. At takeover, the number of reused leaves equals the standby's
replication lag. During split brain, reuse continues as both controllers
consume the same signing capacity. The XMSS results show that the failure
mechanism follows shared stateful signing rather than an LMS-specific behavior.
We next evaluate the cost of preventing controllers from consuming overlapping
OTS state.

\subsection{Cost of Preventing OTS Reuse}
\label{sec:mitigation-cost}

The runtime-failure experiments show that overlapping signing state causes OTS
reuse. We therefore compare three ways to prevent that overlap: synchronous
coordination, disjoint reservation, and stateless signing. Each approach
removes reuse through a different mechanism and introduces a different system
cost.

\begin{figure}[t]
\centering
\includegraphics[width=\columnwidth]{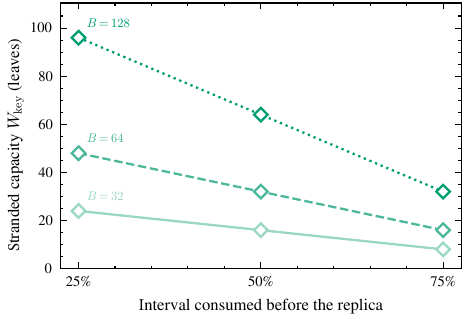}
\caption{Stranded reserved capacity versus the fraction of an
interval consumed before failure (15 trials per point).}
\label{fig:reservation}
\end{figure}
\begin{figure}[t]
\centering
\includegraphics[width=\columnwidth]{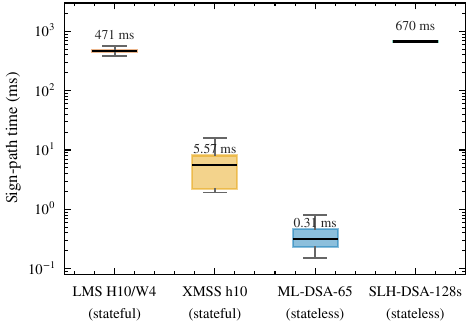}
\caption{Sign-path time for the evaluated signature schemes.
Boxes show the interquartile range over released signatures.}
\label{fig:cost}
\vspace{-.5cm}
\end{figure}

For 
\textbf{\textit{synchronous coordination}}, we release 2{,}100 signatures under S2 with a
healthy peer and measure the acknowledged replication round trip. We then
partition the peer and record the outcome of 1{,}800 signing attempts. For\textbf{\textit{
disjoint reservation}}, we assign A the interval $[0,B)$ and B the interval
$[B,2B)$. We evaluate $B\in\{32,64,128\}$ and consumed fractions
$f\in\{0.25,0.5,0.75\}$ with 15 trials per condition, and measure the capacity
stranded after A fails. For the\textbf{\textit{ stateless comparison}}, we use ML-DSA-65 and
SLH-DSA-128s and compare their sign-path times with LMS and XMSS. The sample
sizes are $n=1000$ for LMS, $n=5078$ for XMSS, and $n=1200$ each for
ML-DSA-65 and SLH-DSA-128s.

S2 releases all 2{,}100 signatures with zero reuse when the peer is reachable.
Acknowledged replication adds 439\,ms at the median (p95 524\,ms) to each
release. During partition, S2 releases 0 of 1{,}800 signing attempts and
produces zero reuse. Disjoint reservation also produces zero reuse across all
135 runs. Fig.~\ref{fig:reservation} shows that stranded capacity follows
$\Wkey=B(1-f)$. For $B=128$, failures at consumed fractions of 0.25, 0.5,
and 0.75 strand 96, 64, and 32 leaves, respectively. Stateless signing removes the OTS-state requirement and therefore requires no OTS-state coordination during takeover. Fig.~\ref{fig:cost} reports the signing costs. Median
sign-path time is 471\,ms for LMS H10/W4, 5.6\,ms for XMSS h10,
0.31\,ms for ML-DSA-65, and 670\,ms for SLH-DSA-128s.

The three approaches prevent OTS reuse through different tradeoffs:
(i) Synchronous coordination preserves safety but loses signing availability when
the peer is unreachable, (ii) Disjoint reservation preserves signing availability
but consumes finite key capacity, (iii) Stateless signing removes the coordination
requirement, but its signing cost depends on the selected scheme. We next
evaluate whether stale signing state can reappear during controller recovery.

\subsection{Recovery from Stale Signing State}
\label{sec:lifecycle}

The runtime experiments show that stale signing state can cause OTS reuse.
Recovery can reintroduce the same problem even after the original fault has
ended. We therefore evaluate whether failback, image rollback, and controller
replacement can restore consumed OTS state, and which recovery mechanisms
prevent reuse.
\begin{table}[t]
\caption{Lifecycle Recovery Outcomes}
\label{tab:lifecycle}
\centering
\scriptsize
\setlength{\tabcolsep}{3.2pt}
\begin{tabular}{@{}llcc@{}}
\toprule
Event & Recovery policy & Trials w/ reuse & Cost / limitation \\
\midrule
\multirow{4}{*}{Failback}
 & direct resume          & 30/30 & --- \\
 & fenced resync          & 0/30  & $+2.7$\,s \\
 & unfenced resync        & 0/30$^{*}$ & update may be lost \\
 & disjoint reservation   & 0/30  & bounded horizon \\
\midrule
\multirow{2}{*}{Image rollback}
 & no anchor              & 30/30 & --- \\
 & TPM epoch anchor       & 0/30  & 6 leaves burned \\
\midrule
\multirow{2}{*}{Split brain}
 & no anchor              & 30/30 & --- \\
 & both TPM anchored      & 30/30 & no cross-replica coordination \\
\midrule
\multirow{3}{*}{Replacement}
 & stale backup           & 30/30 & --- \\
 & live-state copy        & 0/30  & can become stale after copy \\
 & HWM re-enrol           & 0/30  & 10 leaves; $+13.9$\,s \\
\bottomrule
\end{tabular}

\vspace{1mm}
\parbox{\columnwidth}{\scriptsize
$^{*}$No reuse occurred in the reported trials because the raced update
replicated before promotion; the unfenced policy does not guarantee safety.}
\vspace{-.7cm}
\end{table}

For \textbf{\textit{failback}}, we return controller A with its pre-failure state after B has
consumed additional leaves. We compare direct resumption, state transfer from
the live controller, and disjoint reservation using 30 trials per condition.
For \textbf{\textit{image rollback}}, we restore an older controller image and compare recovery
with and without the TPM epoch guard over 30 trials each. We then enable the
TPM guard on both controllers and repeat 30 split-brain trials to test whether
device-local anchoring also prevents concurrent reuse. For \textit{\textbf{controller
replacement}}, we provision new hardware from a stale backup, from the live
controller, or from a backup combined with high-water-mark re-enrolment. Each
replacement policy uses 30 trials.

\begin{figure}[t]
\centering
\includegraphics[width=\columnwidth]{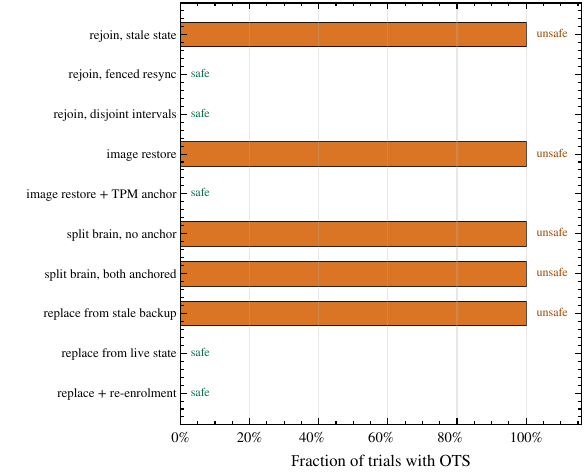}

\caption{OTS reuse by lifecycle event and recovery policy
(30 trials per arm).}
\label{fig:lifecycle}
\vspace{-.3cm}
\end{figure}

\begin{figure}[t]
\centering
\includegraphics[width=\columnwidth]{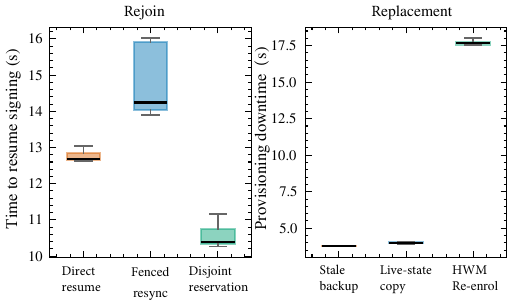}
\caption{Recovery time for the safe failback and replacement policies.}
\label{fig:recovery}
\vspace{-.5cm}
\end{figure}

Table~\ref{tab:lifecycle} and Fig.~\ref{fig:lifecycle} report the recovery
outcomes. Direct failback reuses 6.0 leaves per trial in all 30 trials.
Fenced state transfer and disjoint reservation produce zero reuse; recovery
times are 15.4\,s and 10.4\,s, respectively. Image rollback without the TPM
guard also reuses 6.0 leaves per trial. The TPM guard detects the stale image
in all 30 trials and prevents all 180 attempted colliding signatures, at the
cost of burning six leaves. However, anchoring both controllers does not
prevent split-brain reuse: both anchored and unanchored conditions reuse 5.0
leaves per trial in all 30 trials. Replacement from a stale backup reuses 8.0
leaves per trial. Live-state transfer and high-water-mark re-enrolment (HWM) produce
zero reuse, although the latter burns ten leaves and increases downtime from
3.8\,s to 17.7\,s. Fig.~\ref{fig:recovery} compares the recovery cost of the
safe policies.

The results show that recovery is safe only when the returning controller
uses signing capacity that can be established as unspent. State transfer,
disjoint reservation, and high-water-mark recovery enforce that requirement
through different mechanisms. The TPM guard protects against local image
rollback but does not coordinate two live signers. We next evaluate whether
signing and failover affect PLC control-loop timing.

\subsection{Impact on Control-Loop Timing}

\label{sec:control}

The preceding experiments show how state-management strategies affect signing
safety and availability. The controller must still execute its cyclic control
task during signing, failover, and communication loss. We therefore test
whether signing-plane activity affects control-loop timing.

A periodic \texttt{SCHED\_FIFO} task with \texttt{mlockall} executes a
10\,ms control cycle on cores 0--1, while the signing process runs on cores
2--3. We evaluate four conditions: idle, signing, failover, and network
partition. Each condition includes ten runs of 3{,}000 cycles, for a total of
120{,}000 control cycles. We record the response time from task release to
completion and count deadline misses.

\begin{table}[t]
\caption{Control-Loop Response Time Under a 10\,ms Period}
\label{tab:control}
\centering
\scriptsize
\setlength{\tabcolsep}{4pt}
\begin{tabular}{@{}lrrrrc@{}}
\toprule
Signing condition & p50 & p99 & p99.9 & Max. & Deadline \\
 & ($\mu$s) & ($\mu$s) & ($\mu$s) & ($\mu$s) & misses \\
\midrule
Idle          & 15.1 & 46.7 & 87.2  & 2540 & 0 \\
Signing       & 14.4 & 36.4 & 51.8  & 689  & 0 \\
Failover      & 14.7 & 59.5 & 127.4 & 2846 & 0 \\
Partition     & 14.4 & 38.3 & 65.4  & 744  & 0 \\
\bottomrule
\end{tabular}
\vspace{-.5cm}
\end{table}

Table~\ref{tab:control} reports the timing results. Median response time
remains near $15\,\mu$s across all four conditions, and the 99.9th percentile
remains below $130\,\mu$s. No control cycle exceeds the 10\,ms deadline. The
largest observed response time is 2.846\,ms during failover. The control loop
also meets every deadline during network partition, even though synchronous
coordination prevents the signing plane from releasing signatures.

The results show that signing-plane failures do not interrupt the control task
on the evaluated platform. In particular, loss of signing availability during
a partition does not imply loss of control availability. This separation
allows the signing plane to fail safely without forcing the controller to stop
its cyclic task.

\section{Conclusion}
\label{sec:conclusion}

We evaluated how failover and recovery affect stateful HBS signing on a
two-controller OpenPLC testbed. The experiments identify overlapping signing
state as the central cause of OTS reuse. A stale takeover reuses exactly the
number of leaves missing from the standby, while split brain allows both
controllers to consume the same OTS capacity concurrently. Local durability
does not prevent either failure.

The evaluated safeguards prevent reuse through different tradeoffs.
Synchronous coordination preserves OTS safety but blocks signing when replicas
cannot communicate. Disjoint reservation preserves both safety and
partition-time signing availability until the assigned capacity is exhausted,
at the cost of finite signing capacity and stranded leaves after failure.
Lifecycle recovery follows the same principle. Failback, image rollback, and
controller replacement are safe only when the returning signer resumes from
capacity established as unspent. Fenced state transfer, high-water-mark
recovery, and disjoint reservation provide different ways to enforce that
requirement. A TPM monotonic counter detects local rollback but cannot
coordinate two concurrently active replicas. Stateless signatures remove the
shared OTS state and therefore eliminate this coordination requirement.

These results show that stateful HBS can support redundant controllers without
sacrificing OTS safety, but partition-time signing availability requires
preallocated capacity or another mechanism that prevents overlapping state.
Disjoint reservation provides that property only for a bounded signing
horizon. Future work should examine coordination and hardware mechanisms that
extend this guarantee to longer outages, larger replica sets, and more complex
controller recovery workflows.


\begin{thebibliography}{9}

\bibitem{sp800208}
NIST, ``Recommendation for Stateful Hash-Based Signature Schemes,''
NIST Special Publication 800-208, Oct. 2020.

\bibitem{ietfhbs}
T. Wiggers et al., ``Hash-based signatures: State and backup
management,'' IETF Internet-Draft draft-ietf-pquip-hbs-state-04,
Feb. 2026.

\bibitem{kelsey2025}
J. Kelsey, N. Lang, and S. Lucks, ‘Turning Hash-Based Signatures into Distributed Signatures and Threshold Signatures’, IACR Communications in Cryptology, vol. 2, no. 2, 2025.

\bibitem{fluhrer2023}
S. Fluhrer, ``Oops, I did it again revisited: Another look at reusing
one-time signatures,'' Cryptology ePrint Archive, Report 2023/1905,
2023.

\bibitem{fips204}
NIST, ``Module-lattice-based digital signature standard (ML-DSA),''
FIPS 204, Aug. 2024.

\bibitem{fips205}
NIST, ``Stateless hash-based digital signature standard (SLH-DSA),''
FIPS 205, Aug. 2024.

\bibitem{openplc}
T. R. Alves et al., ``T. R. Alves, M. Buratto, F. M. de Souza and T. V. Rodrigues, "OpenPLC: An open source alternative to automation," IEEE Global Humanitarian Technology Conference (GHTC 2014), San Jose, CA, USA, 2014, pp. 585-589.

\bibitem{causal}
R. Das and G. Agendia, "Process-Aware Anomaly Detection in Industrial Control Systems Using Frequency-Based Causal Structure Analysis," 2025 IEEE World AI IoT Congress (AIIoT), Seattle, WA, USA, 2025, pp. 0228-0234.

\bibitem{multi}
R. Das, A. Werth and T. Morris, "A Multi-Layered Embedded Intrusion Detection Framework for Programmable Logic Controllers," 2025 IEEE 7th International Conference on Trust, Privacy and Security in Intelligent Systems, and Applications (TPS-ISA), Pittsburgh, PA, USA, 2025, pp. 419-426.

\bibitem{PUF}
A. Oun, R. Das, C. Hess, A. Barat and S. Kaya, "A PUF-Based Security Framework for Fault and Intrusion Detection," 2026 IEEE International Conference on Consumer Electronics (ICCE), Dubai, United Arab Emirates, 2026, pp. 1-6.

\bibitem{liboqs}
D. Stebila and M. Mosca, ``Post-Quantum Key Exchange for the Internet and the Open Quantum Safe Project,'' in \emph{Proc. SAC}, 2016.


\bibitem{buchmann2011xmss}
J. Buchmann, E. Dahmen, and A. H\"ulsing,
``XMSS - A Practical Forward Secure Signature Scheme based on Minimal Security Assumptions,'' in \emph{Proc. PQCrypto}, 2011.

\bibitem{bruinderink2018}
L. Groot Bruinderink and A. Hülsing, ‘``Oops, I Did It Again’’ -- Security of One-Time Signatures Under Two-Message Attacks’, in Selected Areas in Cryptography -- SAC 2017, 2018, pp. 299–322.
\bibitem{mcgrew2016}
D. McGrew, P. Kampanakis, S. Fluhrer, S.-L. Gazdag, D. Butin, and J. Buchmann, ‘State Management for Hash-Based Signatures’. 2016.

\bibitem{etsi103692}
ETSI, ``CYBER; State management for stateful authentication mechanisms,''
ETSI TR 103 692 V1.1.1, Nov. 2021.
\bibitem{wagner2024}
A. Wagner, F. Oberhansl, and M. Schink, ‘Extended version—to be, or not to be stateful: post-quantum secure boot using hash-based signatures’, Journal of Cryptographic Engineering, vol. 14, no. 4, pp. 631–648, Nov. 2024.



\bibitem{meng2025}
L. Meng et al., "HTM-PQC: Hardening Cryptography Keys Under the Trend of Post-Quantum Cryptography Migration on Industrial Internet," in IEEE Transactions on Industrial Informatics, vol. 21, no. 4, pp. 3504-3514, April 2025.

\bibitem{liu2026}
C.-H. Liu, ‘Lightweight Hash-Based Post-Quantum Signature Scheme for Industrial Internet of Things’, Computers, Materials and Continua, vol. 86, no. 2, pp. 1–18, 2025.

\end{thebibliography}
\end{document}